\documentclass[final]{agujournal2019}
\usepackage{url} 
\usepackage[finalnew]{trackchanges} 
\usepackage{soul}
\usepackage{amsmath}
\usepackage{amssymb}
\usepackage{bm}
\usepackage{indentfirst}
\usepackage{lineno}
\usepackage{graphicx}
\usepackage{array}
\usepackage{gensymb}

\IfFileExists{latexml.sty}{\usepackage{latexml}}{}
\providecommand{\iflatexml}{\iffalse}
\usepackage[final]{listings}
\iflatexml
  \newcommand{\MadaCodeTextColor}{\color{white}}
  
  \lstdefinestyle{MadaCodeColors}{backgroundcolor=\color{black}}
\else
  \definecolor{MadaCodeBackground}{HTML}{272822}
  \definecolor{MadaCodeFrame}{HTML}{595B50}
  \definecolor{MadaCodeText}{HTML}{F8F8F2}
  \definecolor{MadaCodeMuted}{HTML}{A6A88A}
  \definecolor{MadaCodeNumber}{HTML}{59616A}
  \definecolor{MadaCodeKeyword}{HTML}{66D9EF}
  \definecolor{MadaCodeString}{HTML}{E6DB74}
  \newcommand{\MadaCodeTextColor}{\color{MadaCodeText}}
  \lstdefinestyle{MadaCodeColors}{
    backgroundcolor=\color{MadaCodeBackground},
    rulecolor=\color{MadaCodeFrame},
    numberstyle=\scriptsize\ttfamily\color{MadaCodeNumber},
    commentstyle=\color{MadaCodeMuted},
    keywordstyle=\bfseries\color{MadaCodeKeyword},
    stringstyle=\color{MadaCodeString},
    literate={→}{{\ensuremath{\rightarrow}}}1
  }
\fi

\lstdefinestyle{MadaCode}{
  basicstyle=\small\ttfamily\MadaCodeTextColor,
  numberstyle=\scriptsize\ttfamily,
  style=MadaCodeColors,
  frame=single,
  framerule=0.45pt,
  framesep=5pt,
  numbers=left,
  numbersep=10pt,
  xleftmargin=18pt,
  xrightmargin=5pt,
  aboveskip=0.6\baselineskip,
  belowskip=0.6\baselineskip,
  columns=fullflexible,
  keepspaces=true,
  showstringspaces=false
}
\lstdefinestyle{MadaTree}{
  style=MadaCode,
  morecomment=[l]{\#}
}
\lstdefinestyle{MadaMarkdownExcerpt}{
  style=MadaCode,
  basicstyle=\footnotesize\ttfamily\MadaCodeTextColor,
  breaklines=true,
  breakautoindent=false,
  breakindent=8pt
}

\begin{document}

\title{MadaAgent: Towards Agentic Workflows for Seismic Processing in Madagascar}

\authors{Yufeng Wang\affil{1}, Jun Zheng\affil{1}, Ying Yang\affil{1}, Yifan Sun\affil{1} and Xiangyun Hu\affil{1}*}

\affiliation{1}{Hubei Subsurface Multi-Scale Imaging Key Laboratory,  School of Geophysics and Geomatics, China University of Geosciences, Wuhan 430074, China}

\correspondingauthor{Xiangyun Hu}{xyhu@cug.edu.cn}

\begin{keypoints}
\item MadaAgent builds and runs Madagascar workflows from survey geometry to post-stack processing using natural-language instructions.
\item The five-stage processing skill and QC guide workflows for two 3D land data sets and one 2D marine line.
\item Independent rebuilds reproduced selected products from the delivered \texttt{SConstruct} scripts without the agent.

\end{keypoints}

\begin{abstract}

Seismic data processing requires practitioners to coordinate heterogeneous operations, inspect intermediate products, and rerun dependent steps when parameters change. We present MadaAgent, an agent built on the Pi coding agent framework that translates natural-language processing objectives into executable Madagascar \texttt{SConstruct} workflows. Custom skills guide seismic processing, visualization, and quality control (QC), and official Madagascar skills guide the use of the underlying tools. The processing skill provides the basic workflow logic for five stages and guides operator and parameter selection. The agent uses local trials and quality-control checks to decide which branches to retain, and SCons records the computational dependencies in an editable build graph. Three managed field runs covered the full processing sequence evaluated here, from survey geometry and prestack shot-gather analysis through velocity analysis, normal moveout correction, time stacking, and post-stack processing. The cases comprise the Teapot Dome and Stratton 3D land data and the Viking Graben 2D marine line. The same stage logic supported survey-specific processing choices and produced a time stack, quality-control figures, and a technical report for each input. Rebuild tests on Stratton and Viking Graben reproduced selected numerical products without the agent. These case studies demonstrate the feasibility of generating reusable seismic processing workflows for both 2D and 3D field data.

\end{abstract}

\section*{Plain Language Summary}

Seismic processing involves a series of connected steps, from checking where the measurements were made to combining records into a section or volume. MadaAgent takes instructions in ordinary language and writes a script that runs these steps with the Madagascar software package. It checks intermediate results and can test a processing choice on a small sample before applying it to the full input. In three tests on field data, it completed the requested workflow for two three-dimensional land data sets and one two-dimensional marine line. It delivered the processing results together with figures, a report, and an editable script that specialists can rerun and refine.

\section{Introduction}

Artificial intelligence supports a range of applications in computational geophysics \cite{bergen2019machine, alkhalifah2021machine, yu2021deep, mousavi2024applications, li2025artificial, wang2026model}. 
Seismic data processing brings together a sequence of decisions about survey geometry, prestack processing, 
and velocity analysis \cite{yilmaz2001seismic, kanfar2025intelligent}. These decisions draw on expert 
knowledge of the data and the processing tools. A change in an upstream parameter can affect several 
downstream products, which must then be identified and recomputed. Agentic AI offers a way to coordinate 
these decisions and operations across processing stages.

Large language models (LLMs) allow agents to interpret a goal, plan a sequence of operations, 
and revise that plan in response to feedback \cite{xi2025rise, abou2025agentic}. Retrieval can 
supply relevant external knowledge as context for the model \cite{lewis2020retrieval}. Agents can 
interleave reasoning with tool use \cite{yao2022react} and maintain state across a long sequence 
of operations \cite{zhou2026mem1}. These capabilities support scientific tasks that involve 
planning, execution, and refinement \cite{ghareeb2026multi}. Applications include experiment 
planning, laboratory automation, simulation, and scientific 
analysis \cite{boiko2023autonomous, m2024augmenting, gao2026autonomous}. 
At the workflow level, agents can use observations from one computational step to 
inform subsequent decisions and document the outcome \cite{zhang2025exploring, lu2026towards}.

In the geosciences, domain-oriented language models support understanding and reasoning in Earth science
\cite{deng2024k2, lin2023geogalactica, zhang2024geogpt, thulke2024climategpt}.
For seismic data, a common approach is to pretrain a large model on unlabeled data using self-supervision, 
for example, by using a masked autoencoder to reconstruct masked input patches \cite{he2022masked}.
The learned representations can then be adapted through task-specific fine-tuning or reused with the encoder frozen.
\citeA{sheng2025seismic} describe a Transformer pretrained on unlabeled seismic images using masked reconstruction and adapted with task-specific decoders for denoising, interpolation, and seismic facies classification.
\citeA{alfarhan2026foundation} use a frozen SeisLM encoder to compare features of observed and modeled traces in full waveform inversion (FWI).
In their synthetic tests, the feature-based objective helps mitigate cycle skipping during early-stage inversion.
These studies show how a pretrained representation can be reused across tasks with related seismic inputs or incorporated into a physics-based solver.
An end-to-end seismic processing workflow adds a different challenge because geometry assignment, noise attenuation, velocity analysis, 
stacking, and post-stack processing require different inputs, algorithms, and quality checks.
Coordinating these stages requires selecting suitable tools, managing dependencies, and evaluating intermediate products.

LLM-based agents offer a way to coordinate such multistage workflows and support geoscientific data analysis and discovery \cite{chen2024llm, pantiukhin2025accelerating, yao2026remoteagent, feng2026earth}. 
In hydrology, researchers investigate LLMs for parameter calibration \cite{zhu2026large} and for configuring and debugging groundwater flow and transport simulations \cite{ma2026autonomous}. 
In geophysics, \citeA{kanfar2025intelligent} use an agent to select and run tools for full-waveform sonic 
data processing, including filtering and spectral analysis. \citeA{chen2026generalizable} introduces the 
Generalizable Automated Geophysical Agent Workflow (GAGAW), which translates natural-language objectives 
into reproducible, tool-based workflows for hydrogeophysical analysis.
For seismic horizon interpretation, \citeA{liu2026horagent} introduce HorAgent, which tracks project state and uses intermediate quality-control evidence to guide expert decisions as sparse picks are extended to survey-scale horizons.
For well log interpretation, \citeA{chen2026welllog} propose a human-in-the-loop multi-agent framework in which engineers can review results and request revisions to workflows combining petrophysical formulas and machine learning tools.
\citeA{wang2026intelligentgeophysical} introduce Seismic AI Agent, which automates seismic processing through a browser-based conversational interface and accesses domain tools through the Model Context Protocol (MCP).
The study demonstrates visualization, denoising, trace interpolation, and processing revisions in response to user feedback on a 3D seismic data set.
In a closely related study, \citeA{fang2026geoagent} introduce GeoAgent for Madagascar and demonstrate a nine-stage processing workflow on 2D land seismic data, using explicit contracts to govern input resolution, parameter handling, and validation of intermediate outputs.
Table~\ref{tab:geoscience-agents} summarizes selected agent architectures and tasks across the Earth sciences.

\begin{table}[htbp]
\caption{Representative applications of LLM-based agents in the Earth sciences.}
\label{tab:geoscience-agents}
\centering
\footnotesize
\setlength{\tabcolsep}{3pt}
\renewcommand{\arraystretch}{1.05}
\begin{tabular}{@{}
  >{\raggedright\arraybackslash}m{0.16\linewidth}
  >{\raggedright\arraybackslash}m{0.18\linewidth}
  >{\raggedright\arraybackslash}m{0.25\linewidth}
  >{\raggedright\arraybackslash}m{0.35\linewidth}@{}}
\hline
\textbf{Domain} & \textbf{Representative work} & \textbf{Agent framework} & \textbf{Main functions} \\
\hline
Geospatial analysis & \citeA{chen2024llm} &
GeoAgent combines Monte Carlo tree search with retrieval, static analysis, and a code interpreter &
Generates and executes code for geospatial data acquisition, analysis, and visualization. \\
Geoscience data discovery & \citeA{pantiukhin2025accelerating} &
PANGAEA GPT uses LangChain and LangGraph to coordinate specialist agents &
Searches the PANGAEA archive, analyzes retrieved data, and produces visualizations and reports. \\
Earth observation & \citeA{yao2026remoteagent} &
RemoteAgent uses a reinforcement-tuned multimodal LLM and Model Context Protocol tools &
Interprets underspecified remote-sensing requests and calls specialist tools for dense predictions. \\
Earth observation & \citeA{feng2026earth} &
Earth-Agent uses a ReAct-style loop and a domain-specific toolkit &
Retrieves geophysical parameters and performs quantitative spatiotemporal analysis of Earth observation data. \\
Hydrological modeling & \citeA{zhu2026large} &
Closed-loop LLM calibration framework with feedback from model evaluations &
Proposes and iteratively refines parameters for the Variable Infiltration Capacity model. \\
Groundwater modeling & \citeA{ma2026autonomous} &
Hydro-Agent pairs a reasoning agent with an execution agent &
Generates and debugs optimization code for inverse modeling of groundwater flow and transport. \\
Borehole geophysics & \citeA{kanfar2025intelligent} &
Autonomous LLM agent with tool selection and execution safeguards &
Processes full-waveform sonic data through operations such as bandpass filtering, clipping, and spectral analysis. \\
Hydrogeophysics & \citeA{chen2026generalizable} &
GAGAW uses multiple agents to coordinate specialized open-source tools &
Translates user requests into workflows for petrophysical conversion, time-lapse inversion, and multisource data fusion. \\
Seismic interpretation & \citeA{liu2026horagent} &
HorAgent tracks project state and incorporates expert review &
Extends sparse horizon picks to survey-scale surfaces and records quality-control evidence for expert decisions. \\
Well log interpretation & \citeA{chen2026welllog} &
Human-in-the-loop multi-agent framework with petrophysical and machine learning tools &
Coordinates well log interpretation and incorporates revision requests from engineers. \\
Seismic processing & \citeA{wang2026intelligentgeophysical} &
Seismic AI Agent combines a Next.js interface, LangGraph orchestration, and MCP tools &
Visualizes seismic sections, denoises and interpolates traces, revises processing from user feedback, and generates reports. \\
Seismic processing & \citeA{fang2026geoagent} &
GeoAgent uses a nine-stage state graph and explicit contracts for Madagascar tools &
Processes 2D land seismic data, resolves inputs, manages parameters, and validates stage outputs. \\
\hline
\end{tabular}
\end{table}

End-to-end 3D seismic processing requires coordinating stages whose outputs become inputs to subsequent operations.
Conventional deep learning can simplify individual operations, and foundation models can transfer learned representations across related tasks.
Across the full workflow, processing geophysicists still inspect intermediate results, revise parameters, and rerun affected steps.
In velocity analysis, for example, residual moveout after normal moveout (NMO) correction may prompt a revision of the velocity picks and a rerun of NMO correction and stacking.
LLM-based agents could reduce the manual effort involved by coordinating tool execution, gathering quality-control evidence, and applying parameter revisions under expert supervision.
Agent plans and tool choices can vary across runs as the model or system configuration changes \cite{gu2025large, su2026survey}.
This motivates our approach of preserving processing decisions in an executable workflow that experts can inspect and update as parameters change.
MadaAgent encodes geophysical processing practice in reusable skills that guide the construction of each workflow.

We introduce MadaAgent, an agent that translates natural-language processing objectives into executable \texttt{SConstruct} workflows for Madagascar. MadaAgent combines project-specific seismic workflow skills with official Madagascar skills in the Pi coding agent framework. MadaAgent inspects the input data, tests candidate operations, and records the evidence behind the processing choices. The resulting build graph preserves those choices and their dependencies, building on the use of Madagascar and SCons for reproducible computational experiments \cite{fomel2007reproducible, fomel2013madagascar}. When users revise a parameter or processing rule, SCons can rebuild the affected targets and reuse current products \cite{knight2005building}. We evaluate MadaAgent on two 3D land data sets and one 2D marine line to examine whether the same stage logic can produce executable workflows across different acquisition geometries and support survey-specific processing decisions. Processing geophysicists retain responsibility for assessing and refining the delivered products.

\section{Methodology}

\subsection{Workflow Overview and Scope}

\begin{figure}[htbp]
\centering
\includegraphics[width=\linewidth]{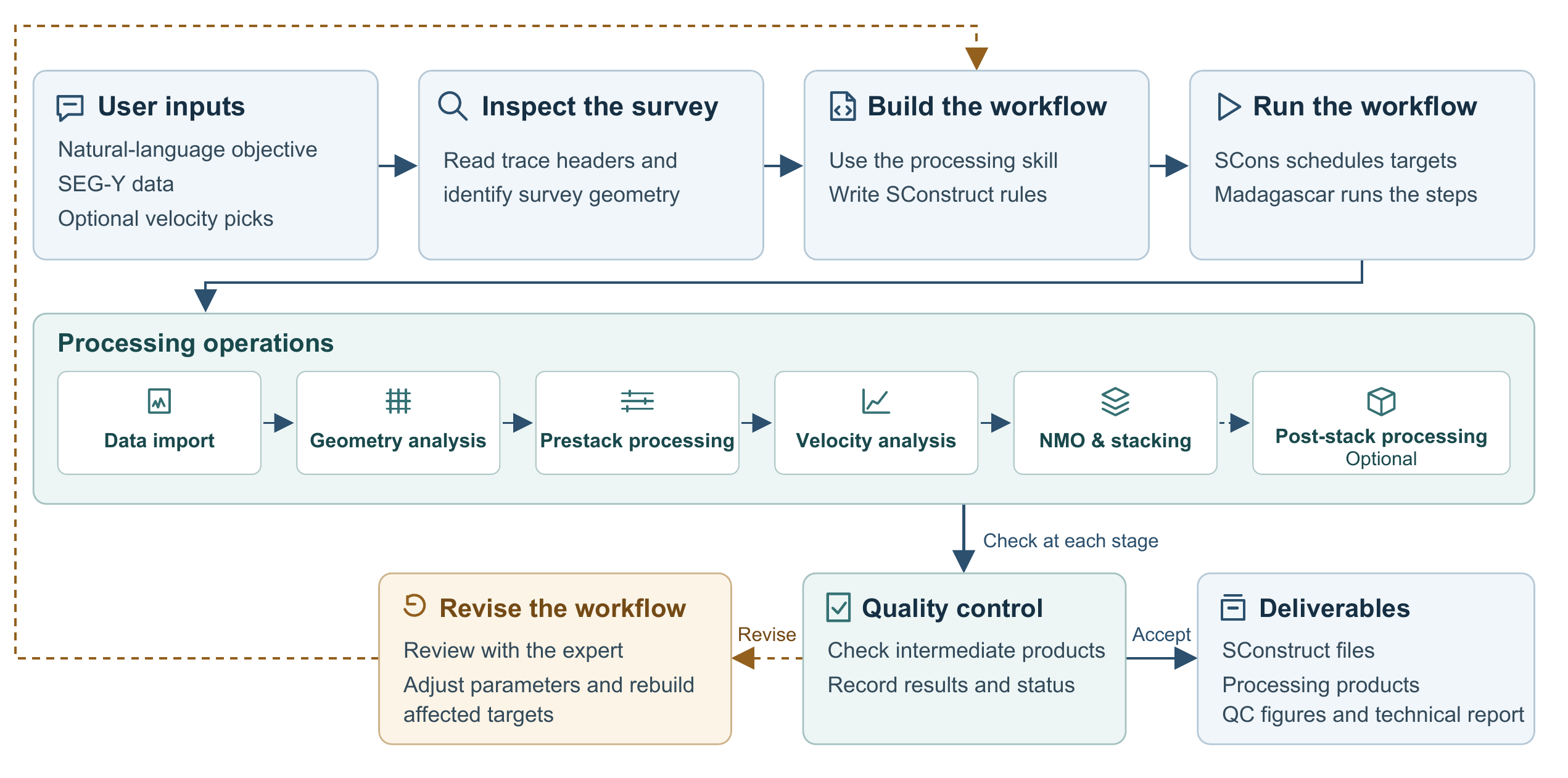}
\caption{MadaAgent seismic processing workflow. The processing skill guides workflow construction. Solid arrows show the path from user inputs to deliverables. The dashed feedback arrow shows how QC observations and expert review inform workflow revisions. Post-stack processing is optional and depends on the requested scope.}
\label{fig:madaagent-workflow}
\end{figure}

MadaAgent takes a natural-language processing objective, seismic data in SEG-Y format, and any available auxiliary inputs, such as velocity picks. Figure~\ref{fig:madaagent-workflow} shows how the agent inspects the input and identifies the requested products. The processing skill organizes workflow construction and execution into five stages: geometry, prestack processing, velocity analysis and time stacking, post-stack processing, and reporting. Geometry includes import and the analysis of source, receiver, and common midpoint (CMP) coverage. The prestack stage uses representative shot gathers to assess candidate operations and prepares the CMP handoff. The velocity stage produces the root-mean-square (RMS) velocity model, normal moveout (NMO) correction, and time stack. Post-stack operations follow the requested objective and the evidence from trials. The report links the processing choices to outputs, parameters, and quality-control (QC) figures.

The deliverable is an initial executable workflow. A new field survey seldom has a reference answer, and a locally favorable parameter change can have adverse downstream effects. The agent can run the requested stages within a user-approved scope and document why it retains, revises, or withholds a branch. Processing geophysicists can edit the delivered \texttt{SConstruct} directly or give the agent feedback and review the rebuilt products. Both routes retain an inspectable computational record of the processing steps.

We use Madagascar because its open-source library provides interoperable processing programs for seismic data \cite{fomel2013madagascar, oren2018madagascar}. The programs exchange intermediate products in Regularly Sampled Format (RSF). Madagascar uses SCons to define build dependencies among raw inputs, processing steps, intermediate products, figures, and final targets \cite{fomel2007reproducible}. The dependency graph supports repeated tests after changes to a processing rule or parameter.

\subsection{System Architecture}

\begin{figure}[htbp]
\centering
\includegraphics[width=0.98\linewidth]{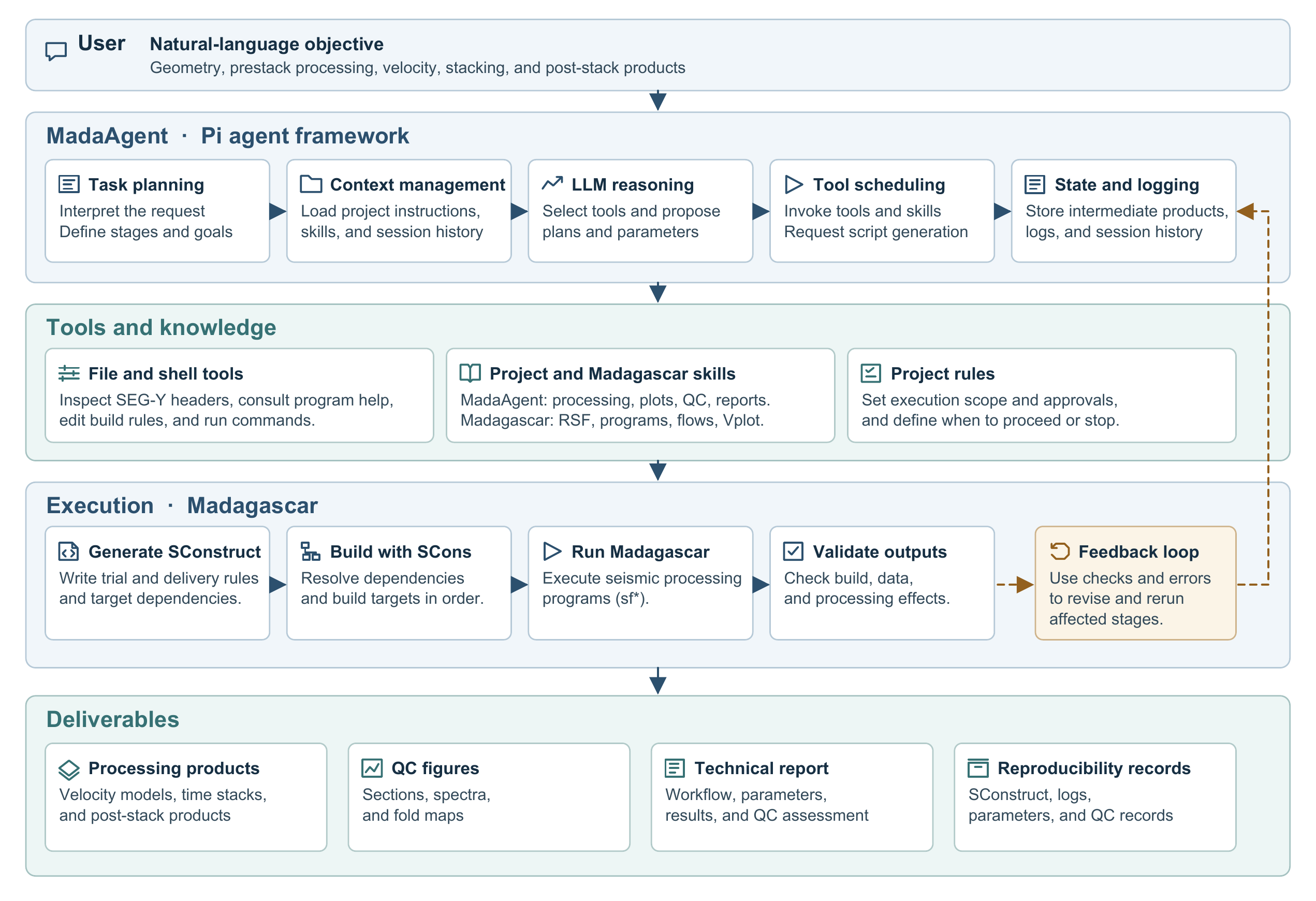}
\caption{MadaAgent architecture in the evaluated configuration. Pi provides the model session and execution tools. The MadaAgent processing skill defines the five-stage workflow logic, and the project QC skill specifies acceptance criteria. Official Madagascar skills provide guidance on data, operators, build rules, and visualization. The agent assembles the build graph, SCons schedules targets, and Madagascar executes the processing operations. QC evidence informs revisions and is recorded with the deliverables.}
\label{fig:madaagent-architecture}
\end{figure}

MadaAgent runs in the Pi coding agent framework (Figure~\ref{fig:madaagent-architecture}), available at \url{https://github.com/earendil-works/pi}. Pi provides 
the model session, conversation context, and built-in file and shell tools. The project launches 
Pi with extensions and standalone prompt templates disabled. The model interprets the objective, 
selects operators, and writes the build rules. SCons resolves the dependencies, and Madagascar 
programs and registered project utilities perform the numerical operations.

The core of MadaAgent is the four project skills in \texttt{.pi/skills}. The \texttt{seismic-\allowbreak processing} 
skill defines the basic rules and workflow logic for all five stages. It guides operator and 
parameter selection, trial design, and \texttt{SConstruct} authoring. The \texttt{seismic-\allowbreak plotting} 
skill defines comparable QC figures and their export. The \texttt{seismic-\allowbreak qc} skill 
defines stage deliverables and acceptance criteria, and \texttt{report-\allowbreak writing} 
assembles technical reports from verified outputs and QC records. The project instructions 
in \texttt{AGENTS.md} define the allowed execution scope, task layout, and conditions for 
proceeding or stopping. A shared checklist links each stage to its deliverables and checks. Pi also 
loads five official Madagascar skills through \texttt{.pi/settings.json}. They cover RSF data handling, 
discovery and use of Madagascar programs, finding reference workflows, writing SCons flows, and Vplot 
visualization. The agent consults these skills when constructing a processing step and 
uses \texttt{sfdoc} to verify the interface of the installed operator before setting its arguments.

Each run has a task directory and a handoff \texttt{SConstruct}. Separate trial scripts and their QC 
records retain the candidates and evidence. The handoff graph includes the dependencies needed to 
rebuild accepted products, including regional inputs and frozen choices such as velocity picks when 
required. Users can execute the handoff graph from the task directory with SCons, Madagascar, and 
the declared dependencies, independently of Pi. The project layout, execution rules, and excerpts from the processing, plotting, and QC skills are given in \ref{app:madaagent-implementation}.

\subsection{Skill-Guided Workflow Construction}

The processing skill organizes the work around the requested deliverables. It describes the basic sequence of operations and how to express their dependencies in \texttt{SConstruct}. The agent follows this guidance to propose operators and parameters for the task. When a comparison is needed, it tests a bounded set of candidates against a fixed baseline and uses QC evidence to choose which branch to carry forward.

Acquisition geometry is analyzed as part of the processing workflow. During SEG-Y import and geometry analysis, the workflow checks source and receiver positions and CMP coverage. It keeps amplitudes and trace headers paired through CMP sorting. The processing skill specifies checks such as using a consistent full- or half-offset convention in velocity scanning and NMO. The workflow uses RMS velocities on the inline--crossline grid for 3D stacking and a line-indexed RMS velocity model for 2D stacking. It records sample-level contributions to distinguish empty bins and samples removed by stretch muting from measured low amplitudes.

\subsection{Stage Verification and Iterative Updates}

Each stage follows a \texttt{GATE}, \texttt{BUILD}, and \texttt{VERIFY} sequence. At the gate, the agent checks prerequisites, records the baseline, candidate scope and acceptance criteria, and confirms that the requested work is authorized. In confirmation mode the agent pauses for approval at the relevant gates. In managed mode it can proceed within the approved task as successive stages meet their checks. During the build it generates or edits the rules and invokes SCons. Verification then tests whether the outputs are suitable for their intended handoff.

The system distinguishes three levels of QC. Build checks establish whether the requested target was produced. Data checks examine properties such as trace--header correspondence, the time and spatial axes, finite values, and coverage. Effect checks are used when a candidate changes the processing outcome. They compare matched baseline and candidate products in specified windows and examine both the intended effect and possible signal loss. For example, an attenuation trial can reduce an energy measure while also weakening a coherent reflection. An inconclusive trial can be documented while retaining an accepted baseline. If an essential upstream product lacks sufficient evidence, the dependent stages remain on hold.

A revision changes the relevant rule or frozen input in the graph. For example, revised velocity picks affect the interpolated model, NMO, stack, and their dependent outputs. SCons can reuse the geometry and CMP handoffs when their inputs and rules are current. The report and QC records retain trial decisions, accepted outputs, and unresolved limitations. The current checks support stage decisions within a run. Learning reusable processing preferences from expert feedback and automating parameter optimization across surveys are future work.

\section{Results}

\subsection{Field Tests}

MadaAgent completed the requested workflow in three managed field runs on two 3D land data sets and one 2D marine line (Table~\ref{tab:field-tests}). In each case, it interpreted the acquisition geometry, built the prestack and velocity-analysis workflows, generated a time stack and post-stack products, and delivered an editable \texttt{SConstruct} and a QC report. The tests used Madagascar 4.3-git and SCons. The Pi logs identify the OpenAI model as \texttt{gpt-6.2-sol} for the completed Stratton and Viking Graben runs and for the Teapot Dome and Stratton repeat runs. The figures show representative geometry and processing checks, including selected local trials from repeat runs, alongside the models and time stacks from the completed runs.

\begin{table}[htbp]
\centering
\caption{Field data used in the three completed managed runs. Trace totals refer to the supplied SEG-Y files. Grid sizes describe the processing extents. The Stratton test used the first acquisition swath of the four-swath project.}
\label{tab:field-tests}
\small
\setlength{\tabcolsep}{5pt}
\renewcommand{\arraystretch}{1.12}
\begin{tabular*}{\linewidth}{@{\extracolsep{\fill}}lcccc@{}}
\hline
Field data & Geometry & Traces & Sample interval & Spatial grid \\
\hline
Teapot Dome & 3D land & 723,991 & 2 ms & $345 \times 188$ CMP bins \\
Stratton, swath 1 & 3D land & 136,530 & 2 ms & $48 \times 230$ CMP bins \\
Viking Graben & 2D marine & 120,120 & 4 ms & 2,142 CDPs \\
\hline
\end{tabular*}
\end{table}

\subsection{Teapot Dome 3D Survey}

\begin{figure}[!htbp]
\centering
\includegraphics[width=\linewidth]{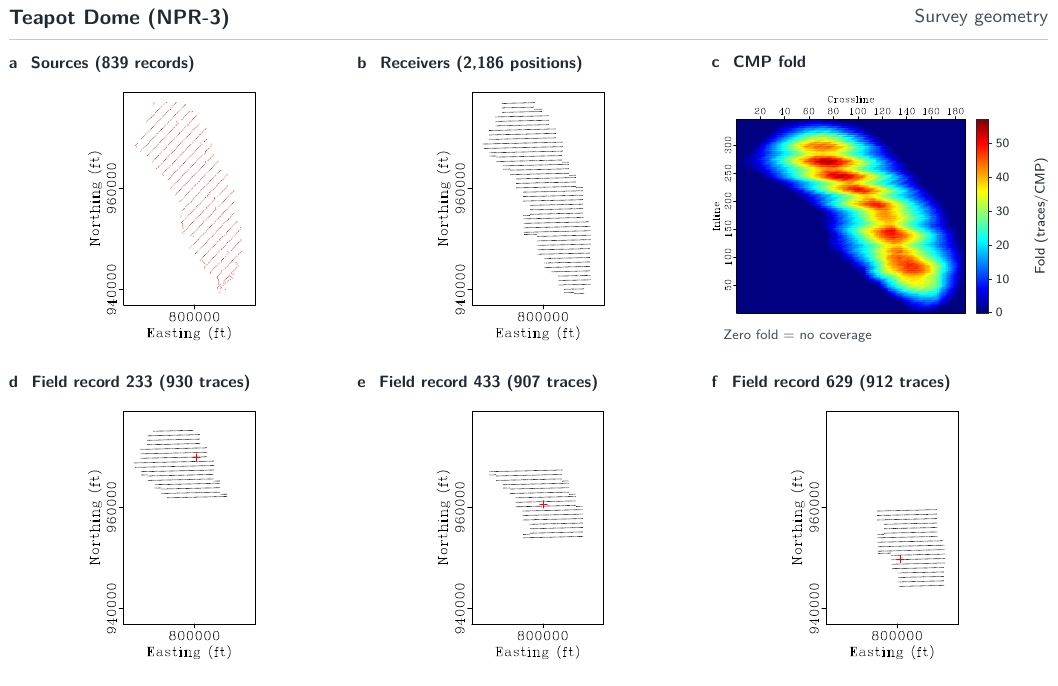}
\caption{Teapot Dome acquisition geometry. Survey-wide (a) source positions, (b) receiver positions, and (c) CMP fold. Panels (d), (e), and (f) show source and receiver positions for field records 233, 433, and 629, respectively.}
\label{fig:npr3-geometry}
\end{figure}

Teapot Dome (NPR-3) is a 3D land survey from Wyoming, USA, made available by the U.S. Department of Energy and the Rocky Mountain Oilfield Testing Center \cite{oren2018madagascar}. MadaAgent recovered the source and receiver geometry and mapped CMP coverage on the inline--crossline grid (Figure~\ref{fig:npr3-geometry}).

\begin{figure}[!htbp]
\centering
\includegraphics[width=\linewidth]{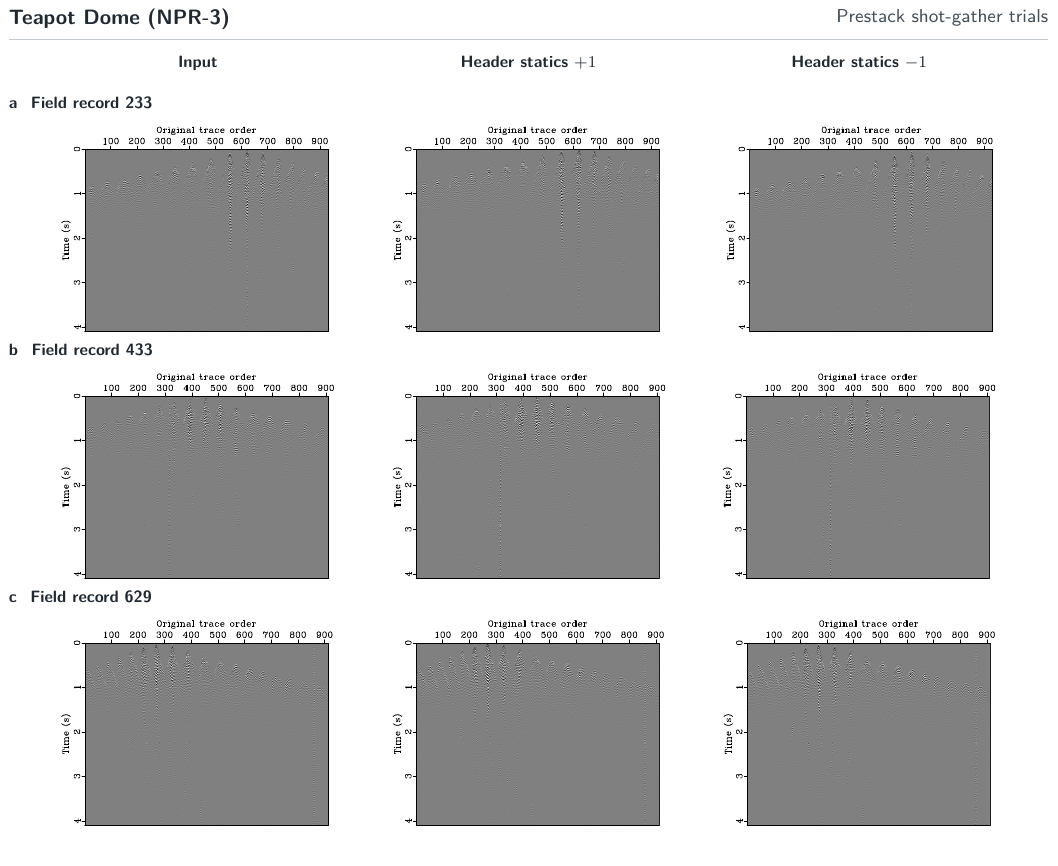}
\caption{Teapot Dome prestack trials for field records (a) 233, (b) 433, and (c) 629. Each row shows the input gather (left), the header statics applied with a positive sign (middle), and the header statics applied with a negative sign (right).}
\label{fig:npr3-prestack}
\end{figure}

\begin{figure}[!htbp]
\centering
\includegraphics[width=0.94\linewidth]{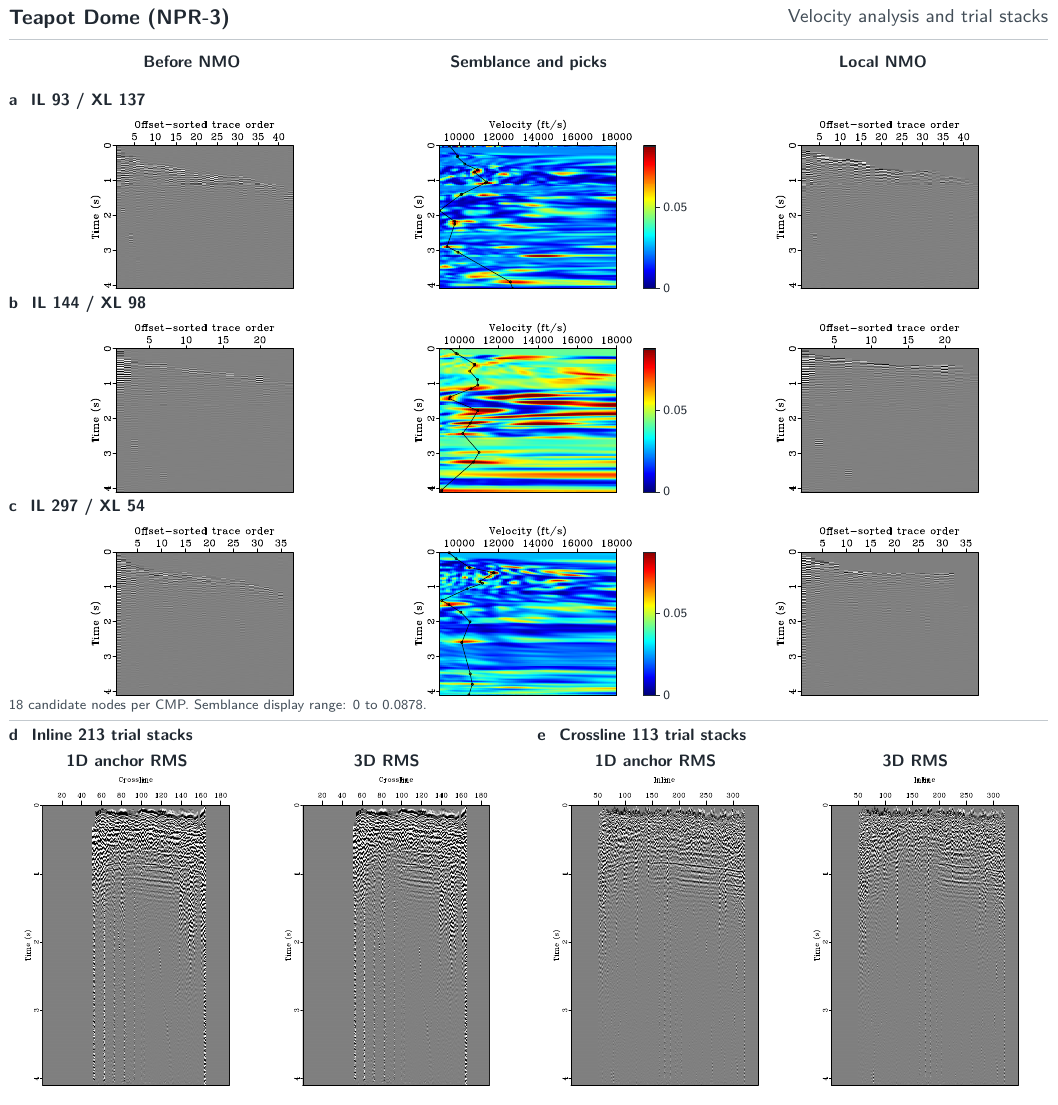}
\caption{Teapot Dome velocity analysis. Semblance picks and NMO tests at IL/XL (a) 93/137, (b) 144/98, and (c) 297/54. Trial stacks on (d) inline~213 and (e) crossline~113.}
\label{fig:npr3-velocity}
\end{figure}

\begin{figure}[!htbp]
\centering
\includegraphics[width=0.95\linewidth]{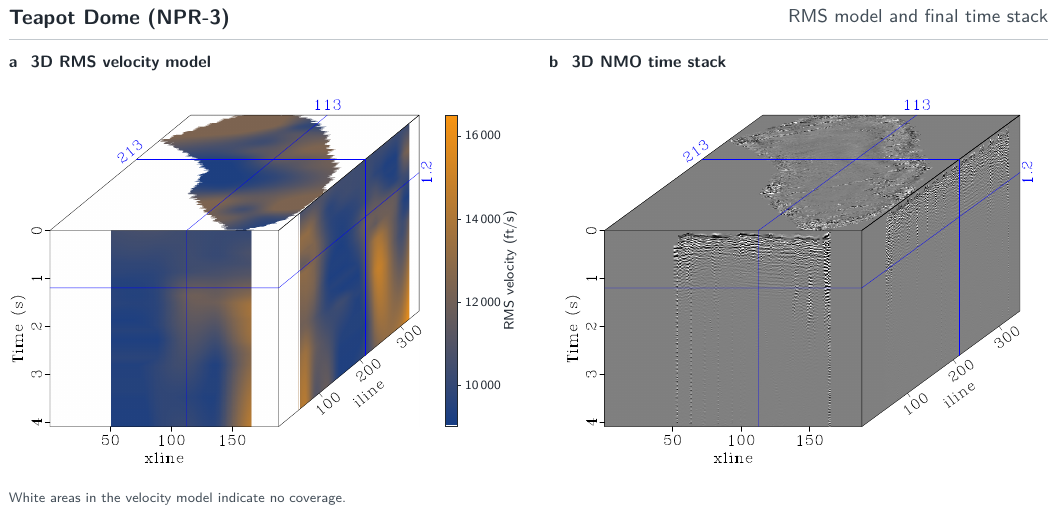}
\caption{Teapot Dome. Orthogonal slices of (a) the 3D RMS model and (b) the NMO time stack.}
\label{fig:npr3-poststack}
\end{figure}

The acquisition spans substantial elevation changes, and the trace headers contain source and receiver static shifts with an ambiguous sign convention. MadaAgent tested both signs on the same representative gathers and used reflection alignment to assess the alternatives (Figure~\ref{fig:npr3-prestack}). The completed run applied the negative sign after the QC comparison supported it. In the separate trial shown here, the evidence was inconclusive and the agent retained the input amplitudes. The velocity panels illustrate semblance picks, local normal moveout (NMO) tests, and trial stacks (Figure~\ref{fig:npr3-velocity}). The completed run produced a 3D root-mean-square (RMS) velocity model and time stack for post-stack processing (Figure~\ref{fig:npr3-poststack}).

\clearpage

\subsection{Stratton 3D Survey}

\begin{figure}[!htbp]
\centering
\includegraphics[width=\linewidth]{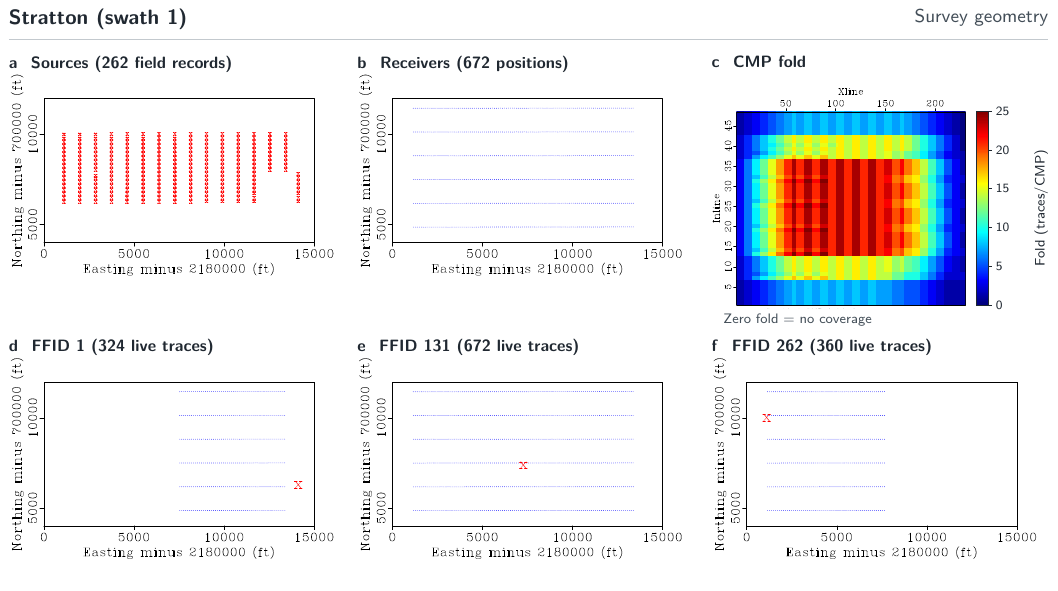}
\caption{Stratton swath~1 acquisition geometry. Swath-wide (a) source positions, (b) receiver positions, and (c) CMP fold. Panels (d), (e), and (f) show source and receiver positions for field records 1, 131, and 262, respectively.}
\label{fig:stratton-geometry}
\end{figure}

\begin{figure}[!htbp]
\centering
\includegraphics[width=\linewidth]{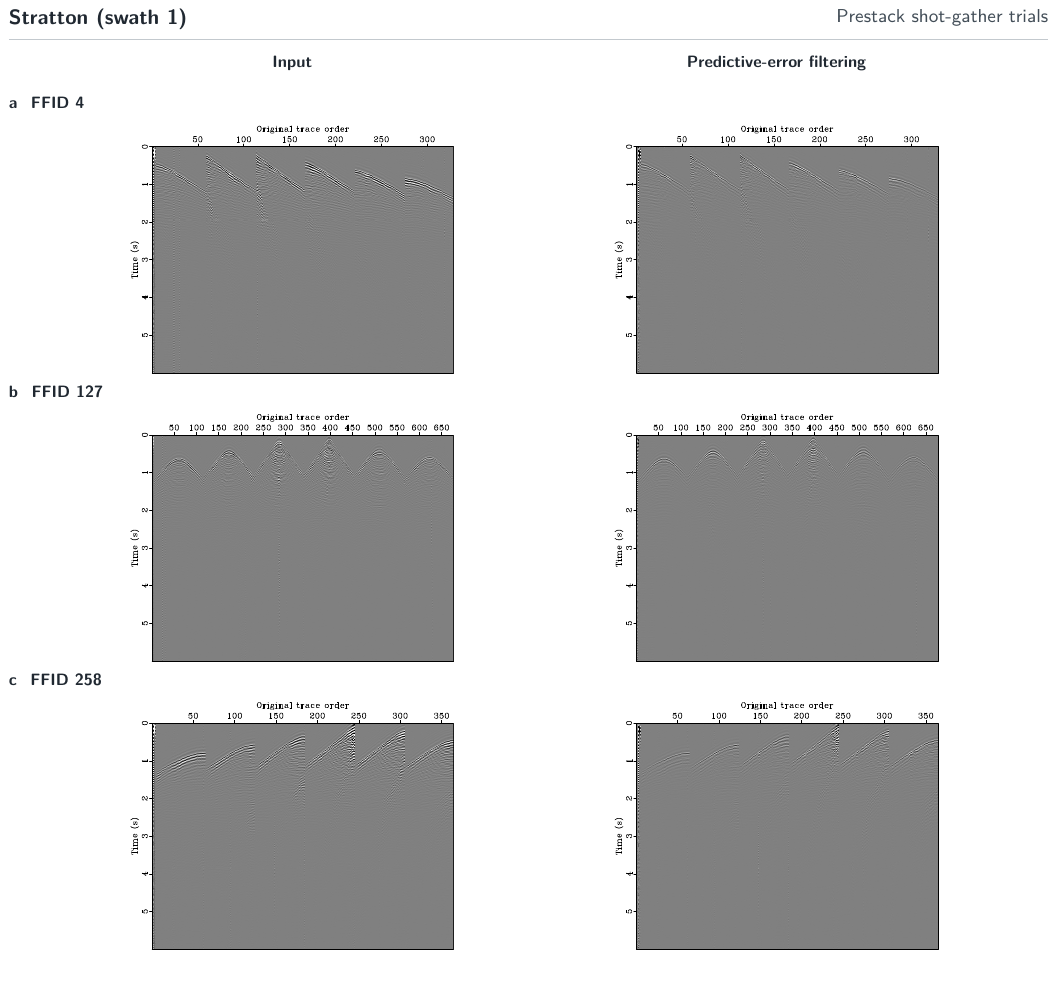}
\caption{Stratton prestack trials for field records (a) 4, (b) 127, and (c) 258. Each row compares the input gather (left) with the result of predictive-error filtering (right).}
\label{fig:stratton-prestack}
\end{figure}

The test used swath 1 of the Wardner Lease 3D survey from Stratton Field, South Texas, USA. MadaAgent identified the swath geometry and binned the live traces on a 3D CMP grid (Figure~\ref{fig:stratton-geometry}). In a representative prestack trial, short-lag correlation in the shot gathers motivated predictive-error filtering. The removed component contained coherent events, so the agent retained the original amplitudes for CMP sorting (Figure~\ref{fig:stratton-prestack}).

\begin{figure}[!htbp]
\centering
\includegraphics[width=0.94\linewidth]{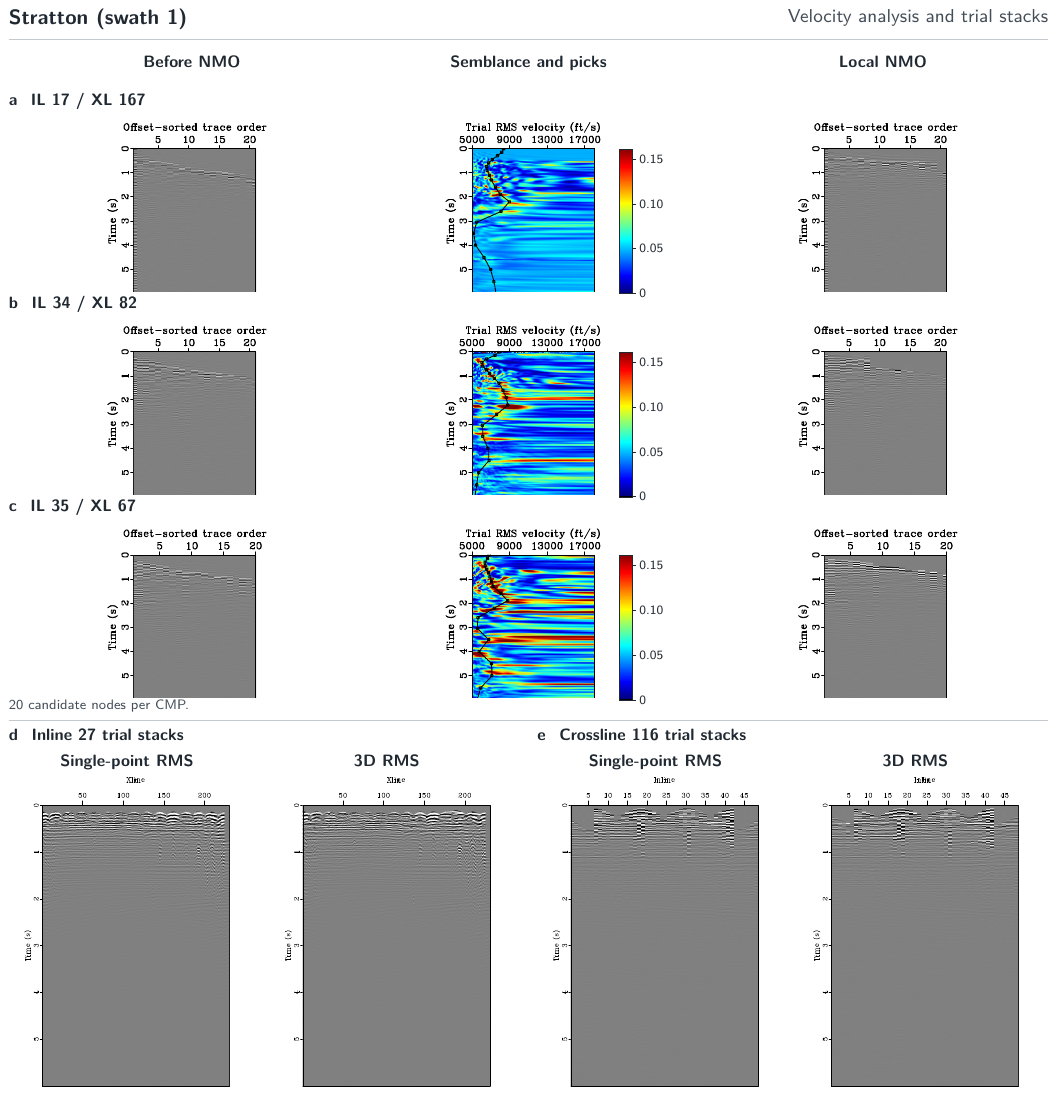}
\caption{Stratton velocity analysis. Semblance picks and NMO tests at IL/XL (a) 17/167, (b) 34/82, and (c) 35/67. Trial stacks on (d) inline~27 and (e) crossline~116.}
\label{fig:stratton-velocity}
\end{figure}

\begin{figure}[!htbp]
\centering
\includegraphics[width=0.95\linewidth]{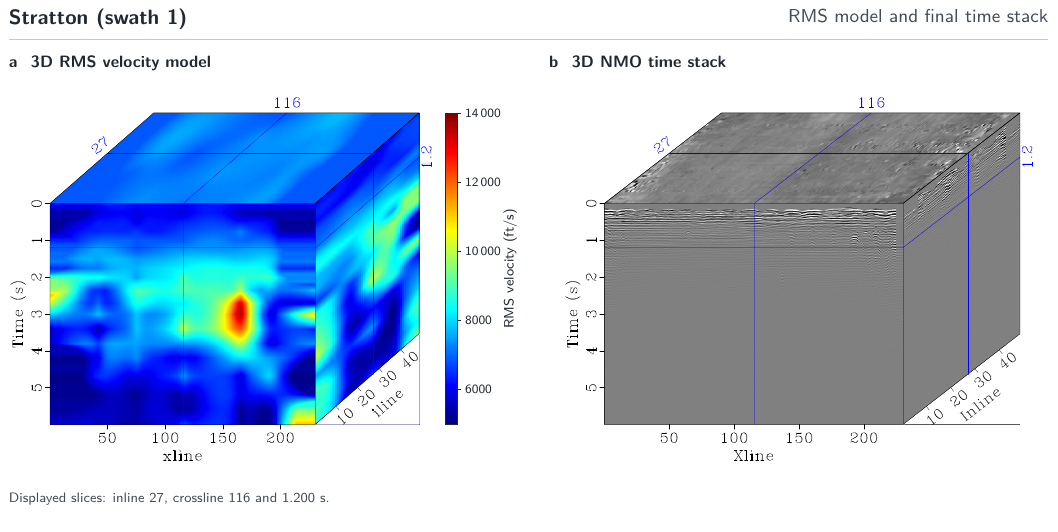}
\caption{Stratton swath~1. Orthogonal slices of (a) the 3D RMS model and (b) the NMO time stack.}
\label{fig:stratton-poststack}
\end{figure}

The velocity panels show local picks and NMO tests, along with trial stacks that compare a single RMS velocity curve with a spatially varying model (Figure~\ref{fig:stratton-velocity}). The completed run delivered the swath-wide 3D RMS model and time stack (Figure~\ref{fig:stratton-poststack}).

\clearpage

\subsection{Viking Graben 2D Line}

\begin{figure}[!htbp]
\centering
\includegraphics[width=\linewidth]{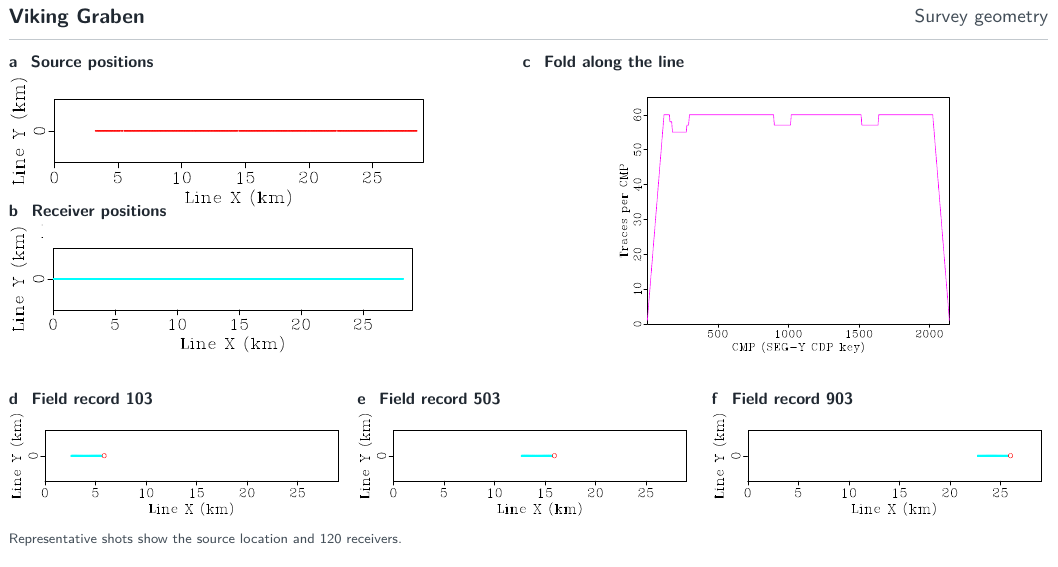}
\caption{Viking Graben acquisition geometry. Along-line (a) source positions, (b) receiver positions, and (c) CMP fold. Panels (d), (e), and (f) show source and receiver positions for field records 103, 503, and 903, respectively.}
\label{fig:viking-geometry}
\end{figure}

\begin{figure}[!htbp]
\centering
\includegraphics[width=\linewidth]{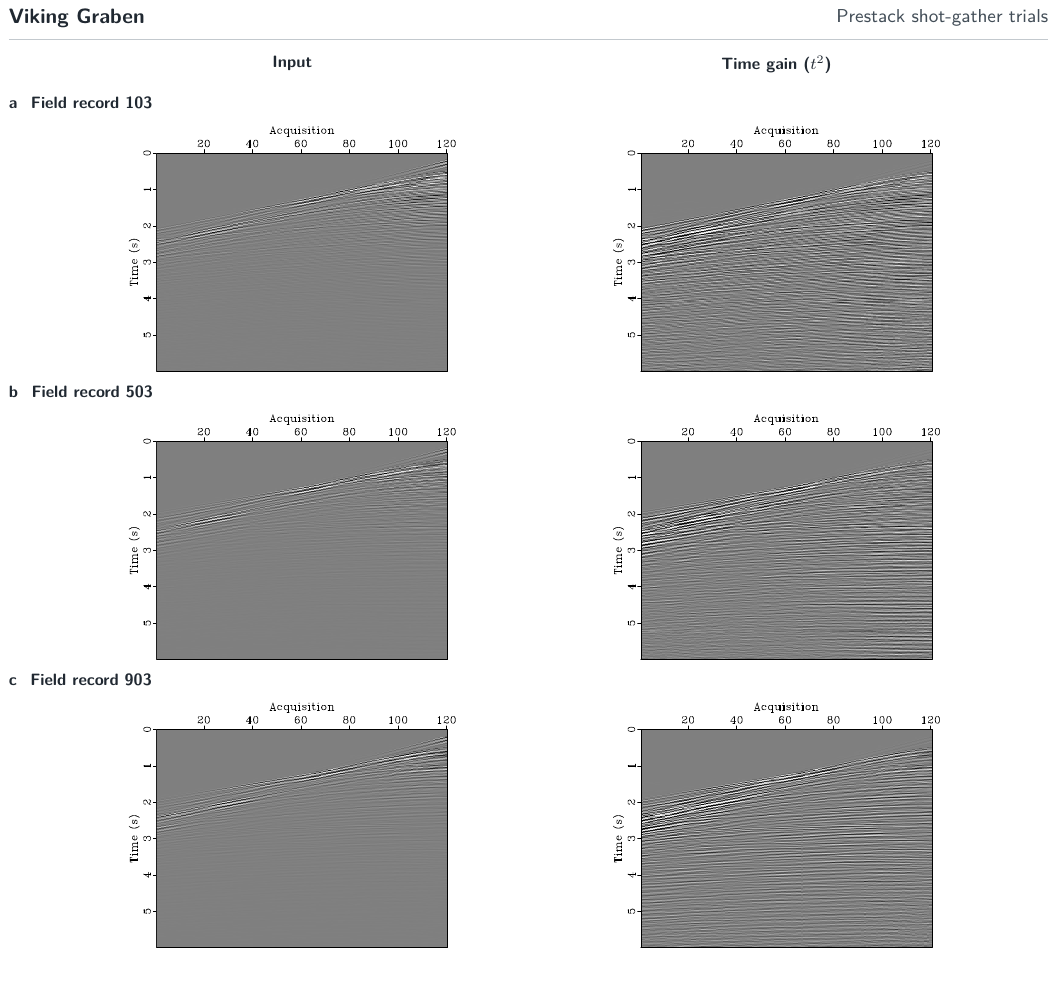}
\caption{Viking Graben prestack trials for field records (a) 103, (b) 503, and (c) 903. Each row compares the input gather (left) with the result of applying a $t^{2}$ time gain (right).}
\label{fig:viking-prestack}
\end{figure}

MadaAgent identified Mobil AVO Viking Graben Line~12 \cite{keys1998viking} as a 2D marine line and 
used the recorded common depth point (CDP) identifiers to recover fold along 
the line (Figure~\ref{fig:viking-geometry}). The input gathers showed coherent arrivals, and 
prestack processing was limited to local trials and CMP sorting. The agent tested a 
power-law time gain on representative gathers to inspect later arrivals and carried 
the original amplitudes into CMP sorting (Figure~\ref{fig:viking-prestack}). 
Automatic gain control (AGC) was used for display in a separate post-stack comparison.

\begin{figure}[!htbp]
\centering
\includegraphics[width=\linewidth]{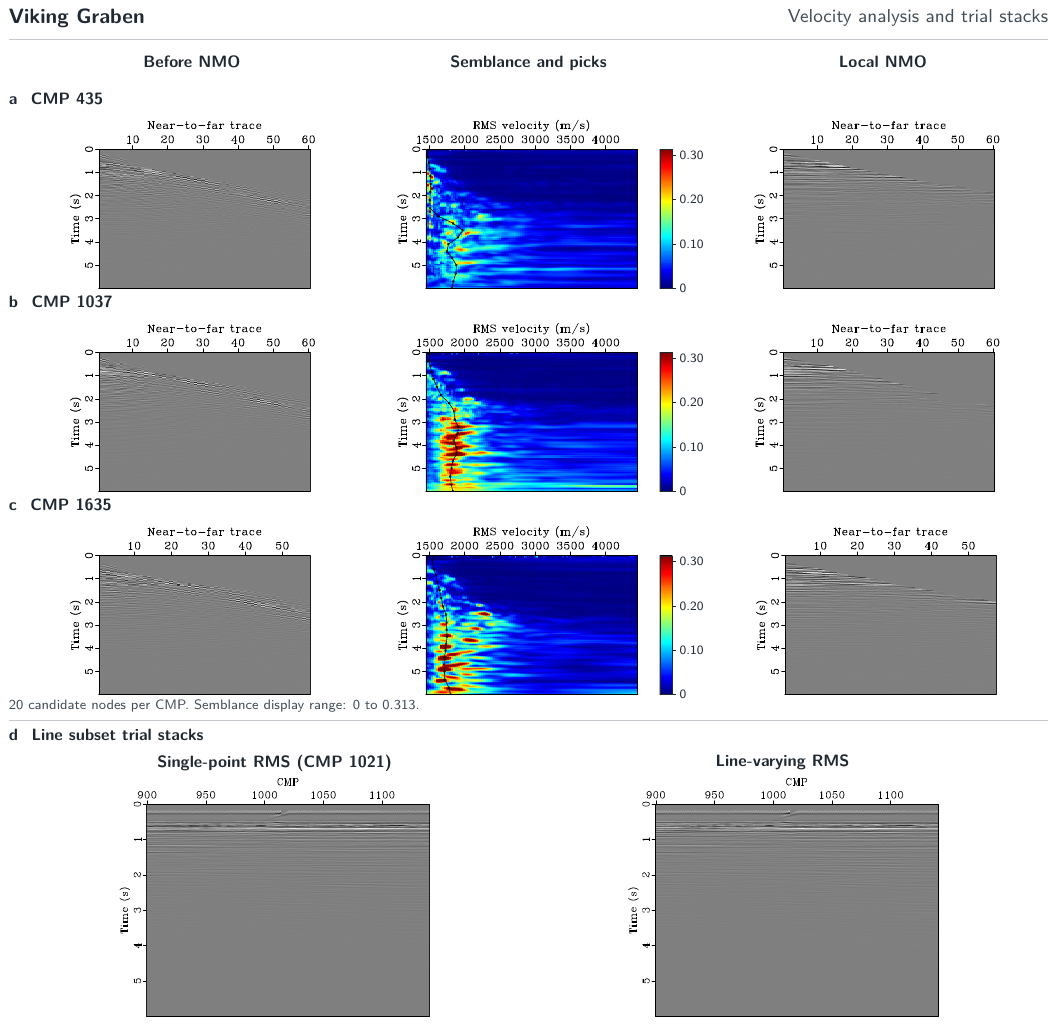}
\caption{Viking Graben velocity analysis. Pre-NMO gathers, semblance picks, and local NMO at CMPs (a) 435, (b) 1037, and (c) 1635. (d) Subset trial stacks using one RMS curve from CMP~1021 and a line-varying RMS model.}
\label{fig:viking-velocity}
\end{figure}

\begin{figure}[!htbp]
\centering
\includegraphics[width=\linewidth]{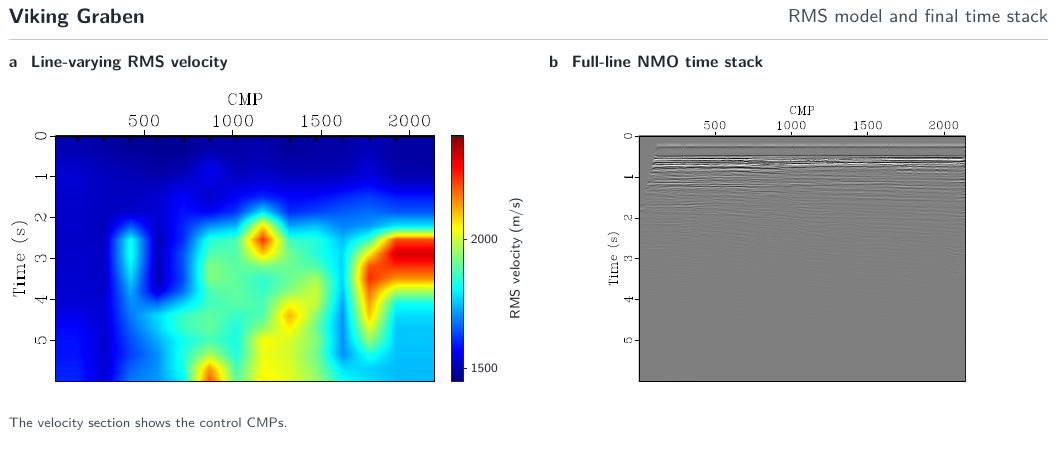}
\caption{Viking Graben. (a) Line-varying RMS velocity with control CMPs. (b) Full-line NMO time stack.}
\label{fig:viking-poststack}
\end{figure}

\begin{figure}[!htbp]
\centering
\includegraphics[width=\linewidth]{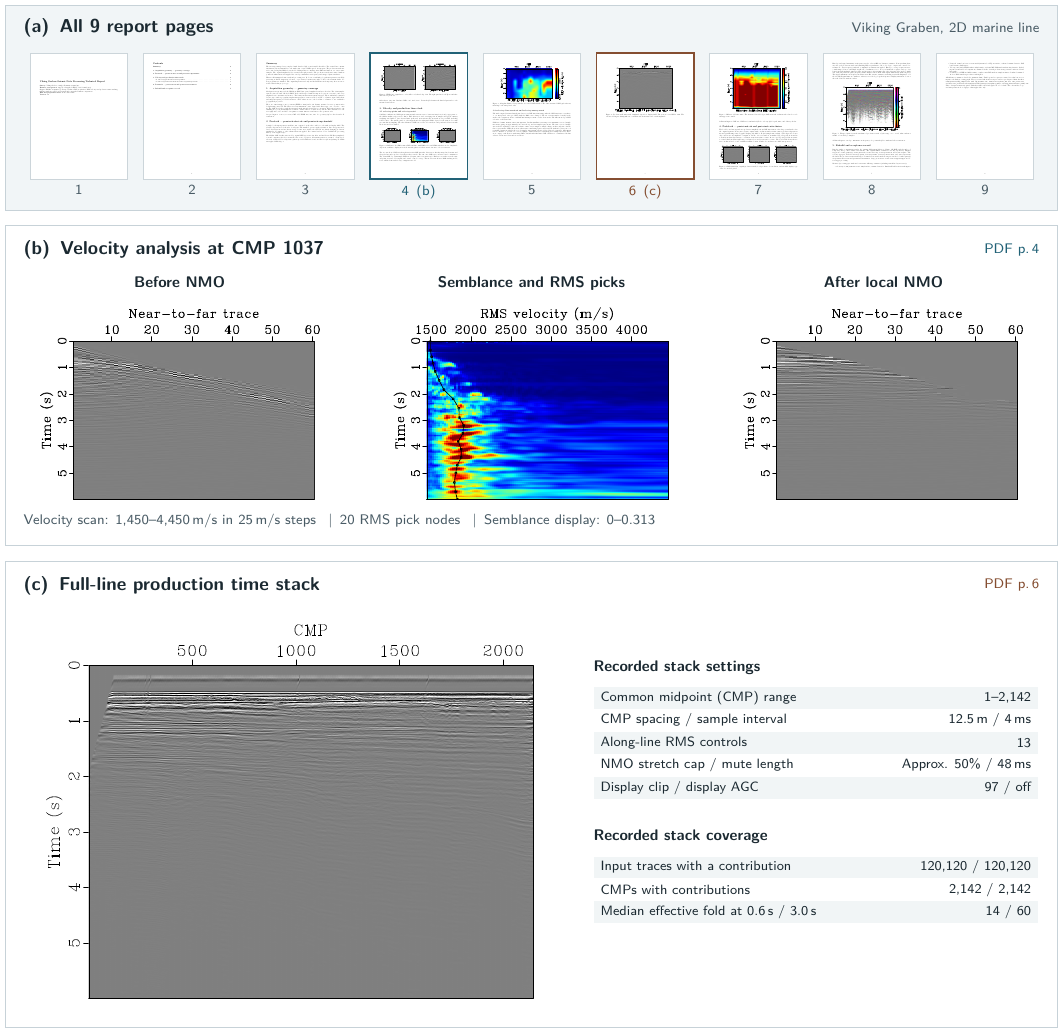}
\caption{Technical report generated by MadaAgent for the Viking Graben line. (a) Overview of all nine report pages. (b) Velocity analysis at CMP~1037 on report page~4. (c) Full-line production time stack with settings and coverage on report page~6.}
\label{fig:viking-report}
\end{figure}

For velocity analysis, the agent used line-indexed RMS velocities and tested NMO and 
stacking on representative subsets (Figure~\ref{fig:viking-velocity}). It then delivered 
the line-wide RMS model and time stack (Figure~\ref{fig:viking-poststack}). MadaAgent 
automatically generated a nine-page technical report from the processing results and 
QC records (Figure~\ref{fig:viking-report}). The report documents the processing steps, 
parameter choices, the evidence used to assess local trials, and instructions for 
rebuilding the deliverables.

\clearpage

\subsection{Cross-Survey Transfer and Workflow Reuse}

The same stage structure supported workflows for both 3D land surveys and the 2D marine line. The prestack comparisons illustrate how MadaAgent uses the processing skill to choose which operators to test and QC evidence to decide which results to carry forward. It makes these choices when constructing the workflow, then records them in a deterministic build script. The three cases provide evidence of cross-survey transfer within the tested scope.

Independent rebuilds reproduced selected numerical products from the Stratton and Viking Graben scripts without the agent. In separate repeat runs on Teapot Dome and Stratton, the agent reached local velocity picks and NMO tests and held the full-survey model and stack when late-time semblance provided insufficient support.

\section{Discussion}

The three completed field runs show that MadaAgent can assemble and execute survey-specific workflows across the tested acquisition geometries. The selected rebuilds establish reproducibility for the products checked. The evaluation includes one completed run per survey. Estimating completion rates and measuring processing quality and time savings against expert workflows require controlled comparisons. Processing quality depends on expert judgment and on QC criteria that test the intended effect and the preservation of useful signal. The present system records the evidence behind local processing decisions, including cases in which it retains a baseline or holds a stage.

A next step is to turn those decisions and expert feedback into reusable guidance. Recursive self-improvement (RSI) could use the recorded trials to propose and test updates to processing rules and parameter choices. Assessing such improvements across surveys requires controlled evaluations with independent cases and task-specific measures of processing quality.

\subsection{Turning Expert Feedback into Reusable Processing Knowledge}

Field data generally lack a reference solution against which every intermediate product can be scored. 
Practitioners instead judge results against the processing objective, the expected behavior of seismic events, 
and comparisons with alternative products. For instance, semblance can guide spatially consistent velocity 
picking \cite{decker2022variational}, and local similarity between the retained and removed components 
can help identify signal leakage during denoising \cite{chen2015orthogonalization}. Each diagnostic 
addresses a specific question. Its interpretation depends on the events, offsets, and time windows 
under review. HorAgent provides a related example in seismic interpretation, where intermediate QC 
evidence is recorded in project state and used to recommend the next action for expert review \cite{liu2026horagent}.

An initial extension of MadaAgent could collect expert judgments through paired comparisons. 
The agent would present two processing products with matched displays and record which result the expert prefers, the rationale, the region of interest, and the conditions for accepting a revision. In velocity analysis, an expert 
might prefer the result with smaller residual moveout on a target reflection at far offsets, provided the 
near-offset event remains continuous. The record would link that judgment to the relevant gathers, time window, 
velocity picks, and changes to \texttt{SConstruct}. MadaAgent could then revise the selected picks, rebuild 
the dependent velocity and stacking products, and present the new gathers and stack for review. Ties and 
inconclusive comparisons would also be recorded. Pairwise-feedback studies show how relative judgments can 
provide a learning signal \cite{christiano2017preferences}. Preferential Bayesian optimization offers one 
way to choose which parameter settings to evaluate next when each rerun and expert review is 
costly \cite{gonzalez2017preferential}.

Improving a result within one survey and improving the agent across surveys require different evidence. 
For the latter, successful revisions and their conditions of applicability could become candidate updates 
to the stage guidance in the project skills or to parameter-search strategies. Reflexion stores verbal feedback for later trials, 
while Agentic Context Engineering accumulates experience through incremental updates to agent 
guidance \cite{shinn2023reflexion, zhang2026ace}. GEPA proposes and evaluates prompt revisions using 
feedback from execution trajectories \cite{agrawal2026gepa}. These approaches suggest a bounded form of 
recursive self-improvement in which an accepted rule changes subsequent runs, which in turn provide 
evidence for revising that rule. A candidate update would be versioned and replayed on held-out cases 
before expert approval. Existing geophysical constraints and basic product checks would remain in force. 
Repairing the case that motivated an update, transferring the repair to related cases, and avoiding 
regressions elsewhere should be evaluated separately \cite{he2026feedback}.

\subsection{Benchmarking Seismic Processing Agents with Synthetic and Field Data}

Testing these improvements requires a benchmark that evaluates processing decisions and final products. A benchmark based only on public field surveys would offer limited control over geology, 
acquisition, and noise, and reference products would be unavailable for many tasks. Numerical simulation 
could supply controlled cases with known acquisition geometry and subsurface properties. OpenFWI illustrates 
how synthetic seismic data can be organized across geological structures for reproducible evaluation of full 
waveform inversion \cite{deng2022openfwi}. A workflow benchmark would also need SEG-Y trace headers, 
documented acquisition geometry, natural-language tasks, and independently specified checks on stage outputs. 
For example, synthetic land surveys could vary the geometry and noise while retaining selected noise-free 
simulations as references for signal preservation.

The benchmark could include three types of tasks. Single-stage tasks would test functions such as reading 
survey geometry or applying NMO with supplied velocities. Multistage tasks would require the agent to 
construct and execute a workflow from SEG-Y import to a 3D stack. Revision tasks would provide feedback 
after an initial run and test whether the agent confines the change to the requested region and rebuilds the correct downstream targets. For instance, a task could request revised velocity picks in specified CMPs and time 
windows while preserving picks elsewhere. An independent evaluator could check the scope of the script edit, 
the effects on the resulting gathers, and reuse of unaffected products. AppWorld provides a 
precedent for judging interactive agents through executable checks on the resulting state of the 
environment \cite{trivedi2024appworld}.

Evaluation should report workflow completion, seismic processing quality, and the cost of iteration as 
distinct outcomes. Completion can be assessed through script execution and required products. Quality 
measures should be chosen for each task, such as signal preservation relative to a noise-free simulation 
or residual moveout after NMO. For velocity analysis, the simulated interval velocity is useful as a 
description of the model. An effective stacking velocity or event-based residual moveout may be a more 
appropriate reference for the processing task. Iteration costs can be reported as rebuild time, number 
of reruns, and expert interventions. Comparisons could include a fixed processing recipe and the same 
agent with and without feedback-derived updates. Entire geological models or acquisition geometries 
should be held out to test transfer. Finally, field cases such as Teapot Dome, Stratton, and Viking Graben could complement the synthetic 
tasks by testing whether the observed gains persist on field data, where processing quality would be 
assessed using expert review and stage-specific QC evidence.

\section{Conclusions}

MadaAgent combines project-specific skills for seismic processing, visualization, quality control, and reporting with official Madagascar skills to build and run seismic workflows. In three managed field runs, the same processing skill supported workflows for two 3D land data sets and a 2D marine line, from acquisition geometry through time stacking and post-stack processing. MadaAgent delivered editable \texttt{SConstruct} scripts and technical reports, and independent rebuilds reproduced selected outputs for Stratton and Viking Graben without Pi. These tests provide a proof of concept for expert-guided processing in which geophysicists can inspect, revise, and rerun an initial workflow. Integration with commercial processing software could bring this approach into existing processing environments. Future work will combine quantitative, stage-specific QC with expert feedback to guide offline recursive self-improvement of processing rules and parameter choices. Held-out synthetic and field benchmarks will test whether these updates transfer to new surveys and improve processing quality.

\section{Data Availability Statement}

The Teapot Dome data are available through the Madagascar project documentation (\url{https://www.ahay.org/RSF/book/data/teapotdome/paper_html/}). The Stratton data are documented in the SEG Open Data catalog (\url{https://wiki.seg.org/wiki/Stratton_3D_survey}); this study uses the first acquisition swath. The Viking Graben input is the Mobil AVO Line~12 prestack SEG-Y data \cite{keys1998viking}, archived at \url{https://doi.org/10.5281/zenodo.23481108}.
The project layout and representative processing, plotting, and QC instructions are documented in \ref{app:madaagent-implementation}.

\appendix
\ifdefined\theHsection
  \renewcommand*{\theHsection}{appendix.\Alph{section}}
\fi
\section{MadaAgent Implementation Details}
\label{app:madaagent-implementation}

\subsection{Repository and Task Layout}

The directory tree below is adapted from the MadaAgent \texttt{README.md}. The project-level files configure Pi and define the workflow rules. Each task stores its own build graphs, retained inputs, and outputs under \texttt{runs/}.

\noindent\begin{minipage}{\linewidth}
\begin{lstlisting}[style=MadaTree]
MadaAgent/
|-- README.md                 # Setup, usage, and rebuild commands
|-- AGENTS.md                 # Execution scope and stage rules
|-- .pi/
|   |-- APPEND_SYSTEM.md      # Role and skill-selection instructions
|   |-- settings.json         # Paths to official Madagascar skills
|   +-- skills/
|       |-- seismic-processing/  # Methods, trials, and build graphs
|       |-- seismic-plotting/    # QC figures and exports
|       |-- seismic-qc/          # Deliverables and acceptance criteria
|       +-- report-writing/      # Technical reporting and delivery
|-- data/                     # Read-only survey inputs
|-- runs/<task>/
|   |-- SConstruct            # Default graph for accepted deliverables
|   |-- trials/               # Stage-specific trial graphs and helpers
|   |-- inputs/               # Retained picks, parameters, report source
|   |-- work/                 # Geometry, prestack, velocity, poststack,
|   |                         # and report directories as needed
|   +-- scratch/              # Task-local RSF payloads and temporary files
|-- scripts/                  # Interpolation, layout checks, and preview
+-- tests/                    # Regression and agent acceptance checks
\end{lstlisting}
\end{minipage}

Within a stage directory, \texttt{trial/} holds candidates and QC records, \texttt{build/} holds intermediate products required by the delivery graph, and \texttt{figures/} holds verified figure products. The task-root \texttt{SConstruct} rebuilds accepted outputs from the original and retained inputs. Trial scripts and QC receipts remain available for inspection outside that dependency graph.

\subsection{Execution Rules and Stage Decisions}

The excerpts below reproduce the engineering principles, execution modes, and rules for using evidence in \texttt{AGENTS.md}. The line numbers follow the original Markdown file.

\noindent\begin{minipage}{\linewidth}
\begin{lstlisting}[style=MadaMarkdownExcerpt,firstnumber=3]
## Engineering principles

- Use verified Madagascar programs or tools registered with the project for computation. Check their interfaces and prerequisites first. Do not invent processing operators on the fly.
- Design trials around the authorized deliverables. Set acceptance criteria first and use a fixed baseline and a bounded set of candidates. Insufficient evidence does not justify widening the search or lowering the criteria afterward. In the final `SConstruct`, keep the dependencies needed to reproduce accepted deliverables according to the [build graph conventions](.pi/skills/seismic-processing/references/build-graphs.md).
\end{lstlisting}
\end{minipage}

\noindent\begin{minipage}{\linewidth}
\begin{lstlisting}[style=MadaMarkdownExcerpt,firstnumber=14]
### Execution modes

- **Confirmation mode (default).** Present the plan and wait for approval before executing the task. Before the first build of each stage and before moving from a local trial to the full survey, give the current inputs, objective, scope, and any available time estimate. Pause if that gate has yet to be approved. Reuse explicit approval for the same gate and scope. Silence does not constitute approval.
- **Managed mode (explicitly enabled by the user).** Set out the survey and inputs, task directory, stages and stopping point, local and full-survey scope, deliverables, and budget. Treat the plan as approved within the scope explicitly authorized by the user. Advance automatically after passing the gates, without repeated confirmations for each stage or full-survey run. Managed mode applies only to the current task. It respects "generate only" and "local only" limits and does not replace tool approvals.
- **Limits for both modes.** Authorization, the [execution and budget gates](.pi/skills/seismic-processing/SKILL.md#level-1-cross-survey-constraints), and QC all apply. Stop if upstream checks or acceptance fail. Confirm any added stage, wider scope, changed input, material change of plan, or overwrite of deliverables first. Deletion and cleanup require separate authorization.
\end{lstlisting}
\end{minipage}

\noindent\begin{minipage}{\linewidth}
\begin{lstlisting}[style=MadaMarkdownExcerpt,firstnumber=30]
- Base decisions on the current task's inputs and evidence. Do not look up answers from examples or treat historical or reference results as measurements from this task.
- Run the task under the rules and acceptance terms set at the start. Record evidence of rule defects without changing the rules, lowering acceptance thresholds, or expanding authorization mid-task. Improve the rules in a separate development task, using reproducible failures and independent samples for [behavioral acceptance](tests/agent-acceptance.md). Rule changes do not alter existing tasks automatically.
\end{lstlisting}
\end{minipage}

\subsection{Representative Skill Excerpts}

The excerpts below show how the three project skills guide stage execution, specify comparable figures, and define quality-control checks. Line numbers follow the original Markdown files.

\noindent\begin{minipage}{\linewidth}
\textbf{Processing.} \path{.pi/skills/seismic-processing/SKILL.md}
\begin{lstlisting}[style=MadaMarkdownExcerpt,firstnumber=12]
- **GATE → BUILD → VERIFY.** At GATE, confirm authorization under [AGENTS.md](../../../AGENTS.md#execution-modes). Declare deliverables, source, samples or scope, targets, and QC levels. Check inputs, upstream outputs, tools, planned output paths, and peak `DATAPATH` space. At BUILD, check syntax first, then build explicit targets per the [build graph conventions](references/build-graphs.md). At VERIFY, use [seismic-qc](../seismic-qc/SKILL.md) to check actual outputs and decide whether they can be released. After VERIFY passes, [run the current stage preview](references/build-graphs.md#preview-only-the-current-stage) as [required by AGENTS.md](../../../AGENTS.md#execution-modes), and wait for it to return before handoff or reporting.
\end{lstlisting}
\end{minipage}

\noindent\begin{minipage}{\linewidth}
\textbf{Plotting.} \path{.pi/skills/seismic-plotting/SKILL.md}
\begin{lstlisting}[style=MadaMarkdownExcerpt,firstnumber=13]
- **Comparable panels.** Use shared extents, axis orientations, key slices, and display scale for the same physical quantity. Use equal XY scale for maps and show time or depth increasing downwards. Label offset-sorted trace order as distance only when true offset coordinates are available. Default to grayscale, zero symmetry, and a shared absolute clip for amplitudes. Mark display AGC and other gains and exclude them as proof of amplitude preservation or improvement. Give units on color bars and distinguish empty coverage from valid zero values.
\end{lstlisting}
\end{minipage}

\noindent\begin{minipage}{\linewidth}
\textbf{Quality control.} \path{.pi/skills/seismic-qc/SKILL.md}
\begin{lstlisting}[style=MadaMarkdownExcerpt,firstnumber=12]
- **`build` (build).** Development may stop at this level. Check dependencies, command exit status, actual targets, and readable payloads. Check the effective RSF `in=` pointer. A header alone, an empty file, or an unverified old output is insufficient. Passing establishes buildability.
- **`data` (data and figures).** Formal deliverables must reach at least this level, which includes `build`. Check valid payload bytes, axes, sampling, units, trace counts and stable IDs, pairing and binning, finite values, and signal in valid areas. Deduplicate payload accounting by `in=`. Distinguish empty bins, placeholder zeros, and measured zeros. Check figure provenance, axes and units, and rendered output for blanks, clipping, or misalignment. Comparisons must use the same source, samples, window, and scale.
- **`effect` (selecting or promoting a branch based on effect).** Build on `data` and use the declared baseline, observation locations, and objective to assess benefit and possible signal damage. Use quantitative evidence or documented visual comparison. No universal percentage improvement applies. Record `SUPPORTED`, `INCONCLUSIVE`, `DEGRADED`, or `NOT_REVIEWED`. For cases where effect does not apply, record `N/A` and follow the deliverable-specific rules.
\end{lstlisting}
\end{minipage}

\acknowledgments

This work received support from the National Natural Science Foundation of China (grants 42574154) and the Fundamental Research Funds for the Central Universities, China University of Geosciences (Wuhan). We thank the Madagascar developers and contributors for developing and maintaining the open-source platform and its official skills. We thank the Bureau of Economic Geology at The University of Texas at Austin for collecting the Stratton seismic data and making them available worldwide for education and training.

Generative AI tools were used to assist with language editing and stylistic refinement. All scientific
content, analysis, and conclusions were developed and verified by the authors.

\bibliography{paper}

\end{document}